\documentclass[a4paper,11pt]{article}
\usepackage{jinstpub} 

\usepackage{xspace}
\usepackage{tikz}

\newcommand{\pdensity}{$P_{\mathrm{density}}$\xspace}
\newcommand{\maxfluence}{$1\times10^{16}$~n$_{\mathrm{eq}}$/cm$^2$\xspace}
\newcommand{\fluenceunit}{n$_{\mathrm{eq}}$/cm$^2$\xspace}

\proceeding{12$^{\text{th}}$ International Workshop on Semiconductor Pixel Detectors for Particles and Imaging (PIXEL2026)\\
8--12 September 2026\\
Miyazaki, Japan}

\title{\boldmath Test-Beam Performance of Monolithic PicoAD Sensors Irradiated with Protons up to $1\times10^{16}$~n$_{\mathrm{eq}}$/cm$^2$}

\author[a,1]{M.~Milanesio\note{Corresponding author.},}
\author[a]{T.~Moretti,}
\author[a]{R.~Cardella,}
\author[a]{C.~A.~Fenoglio,}
\author[a]{L.~Iodice,}
\author[a]{T.~Kugathasan,}
\author[a]{V.~Sriskaran,}
\author[b]{I.~Mateu,}
\author[b]{S.~Braccini,}
\author[c]{M.~Elviretti,}
\author[c]{H.~Rücker,}
\author[a]{F.~Cadoux,}
\author[a]{R.~Cardarelli,}
\author[a]{S.~Débieux,}
\author[a]{Y.~Favre,}
\author[a]{D.~Ferrere,}
\author[a]{S.~Gonzalez-Sevilla,}
\author[a,d]{M.~Nessi,}
\author[e]{L.~Paolozzi,}
\author[a]{and G.~Iacobucci}

\affiliation[a]{Département de Physique Nucléaire et Corpusculaire (DPNC), University of Geneva, 24 Quai Ernest-Ansermet, CH-1211 Geneva 4, Switzerland}

\affiliation[b]{Albert Einstein Center for Fundamental Physics (AEC), Laboratory for High Energy Physics (LHEP), University of Bern, Sidlerstrasse 5, 3012 Bern, Switzerland}

\affiliation[c]{IHP — Leibniz-Institut für innovative Mikroelektronik, Im Technologiepark 25, Frankfurt (Oder), Germany}

\affiliation[d]{CERN, CH-1211 Geneva 23, Switzerland}

\affiliation[e]{School of Physics and Astronomy, University of Birmingham, Edgbaston, Birmingham B15 2TT, United Kingdom}

\emailAdd{matteo.milanesio@unige.ch}

\abstract{Monolithic silicon pixel ASIC prototypes with the PicoAD sensor, a continuous deep gain layer integrated in a 130~nm SiGe BiCMOS process, were irradiated with 18~MeV protons to fluences between $9\times10^{13}$ and \maxfluence and tested with 120~GeV/c pions at the CERN SPS. This contribution presents preliminary results on detection efficiency and time resolution as a function of sensor bias voltage, at a front-end electronics power density of 1.0~W/cm$^2$ and a threshold of seven times the voltage noise. Up to $1\times10^{15}$~\fluenceunit, an efficiency above 98.7\% and a time resolution of 13--16~ps are obtained at 180~V, close to those of the unirradiated ASIC. At $3\times10^{15}$~\fluenceunit, a bias of 400~V is needed to reach 97\% efficiency with a time resolution of 30~ps, while at \maxfluence the efficiency stays below 10\% up to 300~V, the highest sensor bias voltage reachable before early breakdown of this ASIC. The most probable amplitude, measured for tracks in the pixel core, and the slew rate at the timing threshold show that these trends are driven by gain loss.}


\begin{document}
\maketitle
\flushbottom

\section{Introduction}
\label{sec:introduction}

To cope with the large event pile-up expected during the High-Luminosity LHC (HL-LHC) phase, the ATLAS and CMS experiments will add dedicated timing layers with a time resolution of a few tens of picoseconds~\cite{atlasTDR, cmsTDR}. These layers are built with mm$^2$ silicon pads based on low-gain avalanche detectors (LGADs)~\cite{PELLEGRINI201412}, which combine high spatial granularity and excellent timing thanks to an internal gain layer~\cite{Sadrozinski_2017}. Monolithic Active Pixel Sensors (MAPS)~\cite{peric}, which integrate sensor and readout electronics in the same CMOS substrate and are already used in the innermost tracker of ALICE, are a promising alternative for reducing the material budget and simplifying integration.

Within the MONOLITH H2020 ERC Advanced project~\cite{monolith} at the University of Geneva, several prototypes were produced in the SG13G2 130~nm SiGe BiCMOS process of the Leibniz Institute for High Performance Microelectronics (IHP), which offers very fast, low-noise SiGe heterojunction bipolar transistors (HBTs). A prototype without an internal gain layer achieved full efficiency and a time resolution of 20~ps with minimum-ionizing particles (MIPs)~\cite{Zambito_2023}, and its SiGe HBT front-end recovered full efficiency and a time resolution of 45~ps after proton irradiation up to \maxfluence~\cite{Moretti_2024, milanesio2023radiation}.

To further improve the timing performance, the project is developing the picosecond avalanche detector (PicoAD), a monolithic sensor with a continuous deep gain layer. A proof-of-concept PicoAD produced in 2022 operated at a gain of about 20 and reached a time resolution of 17~ps~\cite{PicoAD_TB}, while new prototypes with the same ASIC footprint as in~\cite{Zambito_2023} achieved 12~ps~\cite{Paolozzi2025}. Since the SiGe electronics are radiation-hard, the main challenge for operation at the inner radii of hadron colliders is the radiation tolerance of the gain layer, a known issue for all avalanche-based sensors~\cite{SOLA2022167232}. To address this, we irradiated new PicoAD prototypes at the Bern cyclotron with 18~MeV protons~\cite{Braccini2013, Anders2022} up to \maxfluence, characterized them in the laboratory at the University of Geneva, and tested them at the CERN SPS North Area with 120~GeV/c pions. These proceedings present preliminary results on detection efficiency, time resolution, signal amplitude, and slew rate of the irradiated ASICs as a function of fluence and sensor bias voltage, as shown at the PIXEL2026 conference; a detailed analysis will be reported in a forthcoming publication.

\section{Experimental Setup and Data Samples}
\label{sec:setup}

The ASIC features a matrix of hexagonal pixels with a 100~$\mu$m pitch, read by front-end electronics based on SiGe HBTs, and includes the PicoAD sensor, built on two epitaxial layers of 5 and 15~$\mu$m. Five ASICs from the same wafer were irradiated at the Bern cyclotron to fluences of $9\times10^{13}$, $6\times10^{14}$, $1\times10^{15}$, $3\times10^{15}$~\fluenceunit and \maxfluence. An unirradiated ASIC was measured as a reference.

The ASICs were tested at the CERN SPS North Area with 120~GeV/c pions, using the UNIGE FE-I4 telescope~\cite{FEI4_telescope} to reconstruct tracks, with the setup described in~\cite{Zambito_2023, Paolozzi2025}, at $-15~^\circ$C. Four analog pixels are read out: one is recorded by a LeCroy WaveMaster 820Zi-A oscilloscope at 40~GS/s together with two micro-channel plate photomultipliers (MCPs), and the other three by a LeCroy WaveRunner 9404 oscilloscope at 20~GS/s, both with a 4~GHz bandwidth. All pixels are used for efficiency and signal studies, while only the pixel recorded with the MCPs is used for timing measurements. This contribution reports the data taken with the front-end electronics operated at a power density of 1.0~W/cm$^2$. The sensor bias voltage was scanned from 120~V to 180~V for most ASICs, and up to 210 and 400~V for $1\times10^{15}$ and $3\times10^{15}$~\fluenceunit, respectively. The ASIC irradiated to \maxfluence could not be operated above 300~V because of an early breakdown.

\section{Detection Efficiency}
\label{sec:efficiency}

Events are selected with a single good-quality track and valid signals in both MCPs, and the impact point of each pion on the DUT is obtained by extrapolating the track reconstructed by the FE-I4 telescope. An event is classified as efficient if the DUT signal exceeds seven times the voltage noise $\sigma_{\mathrm{V}}$, the standard deviation of the baseline before the signal. To avoid bias from the telescope's spatial resolution at the outer edges of the four analog pixels, we compute efficiency for tracks inside the two triangles connecting the centers of the four pixels, as done in~\cite{Zambito_2023, Paolozzi2025}.

\begin{figure}[htbp]
\centering
\begin{tikzpicture}
\node[anchor=south west,inner sep=0] (img) at (0,0) {\includegraphics[width=.497\textwidth]{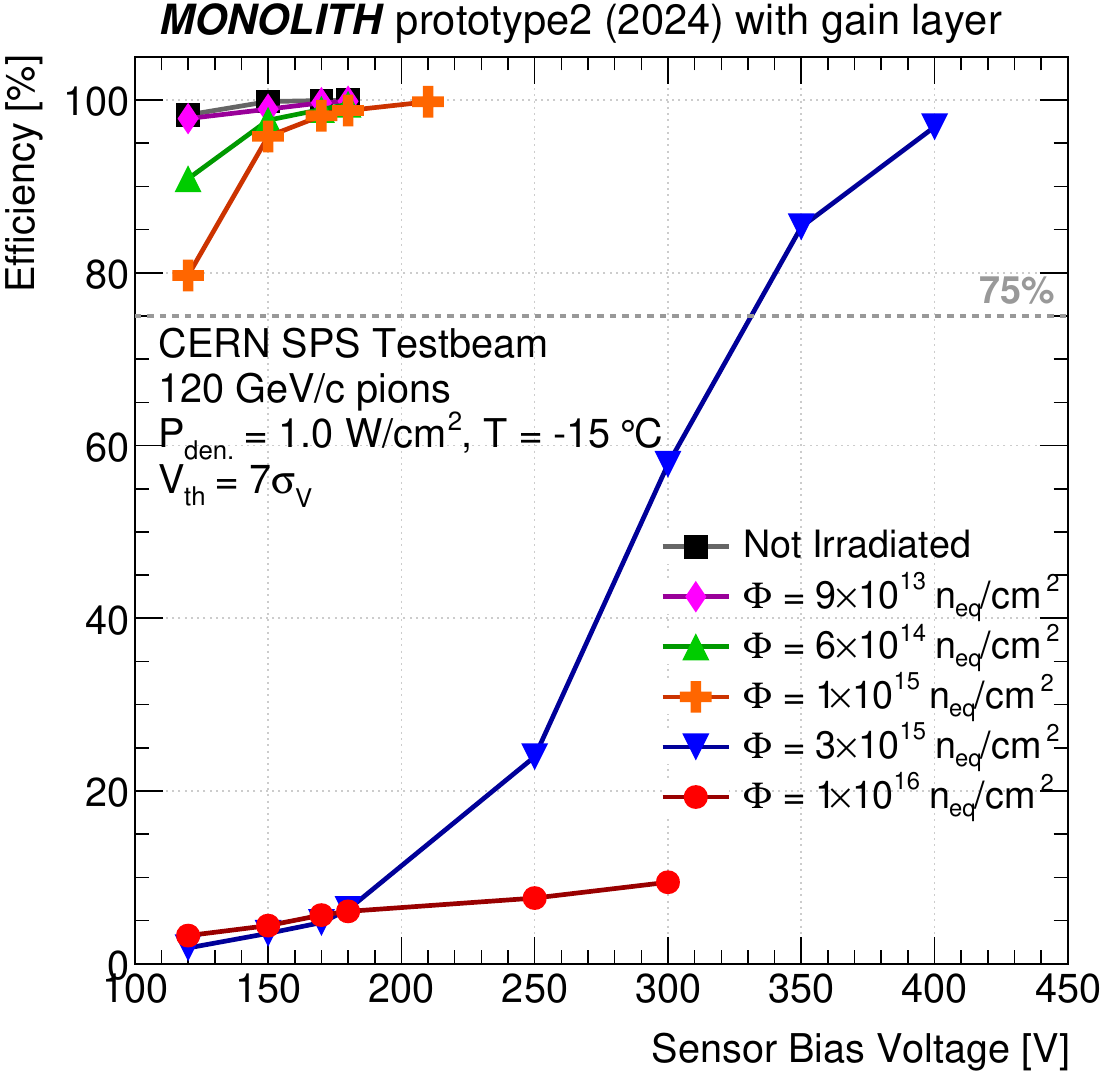}};
\begin{scope}[x={(img.south east)},y={(img.north west)}]
\node[text=red,font=\sffamily\bfseries\large] at (0.315,0.451) {Preliminary};
\end{scope}
\end{tikzpicture}
\hfill
\begin{tikzpicture}
\node[anchor=south west,inner sep=0] (img) at (0,0) {\includegraphics[width=.497\textwidth]{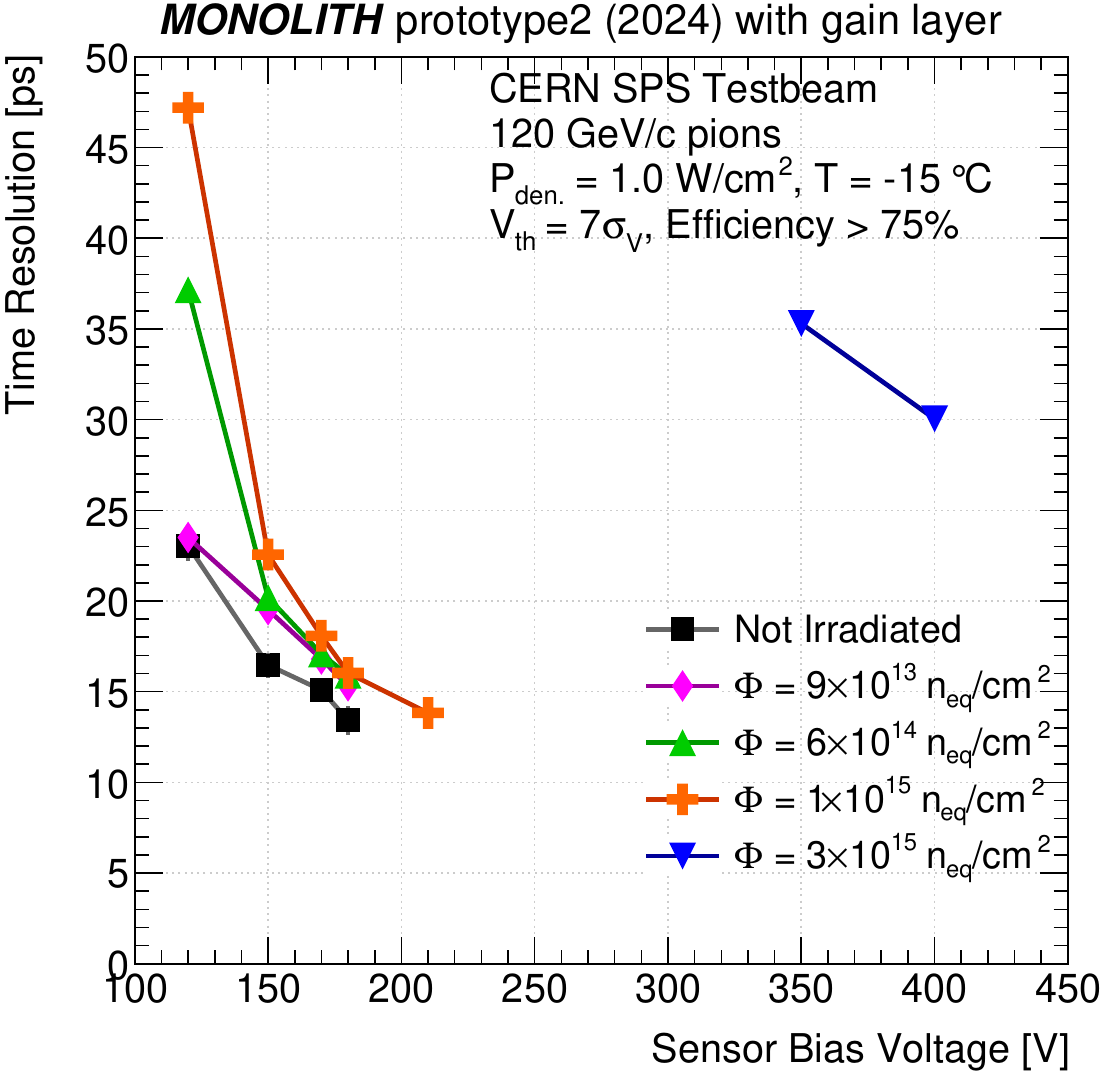}};
\begin{scope}[x={(img.south east)},y={(img.north west)}]
\node[text=red,font=\sffamily\bfseries\large] at (0.443,0.668) {Preliminary};
\end{scope}
\end{tikzpicture}
\caption{\label{fig:results} Detection efficiency (left) and time resolution (right) as a function of the sensor bias voltage for each fluence, at \pdensity = 1.0~W/cm$^2$ and a threshold of $7\,\sigma_{\mathrm{V}}$. The grey dashed line on the left plot marks the 75\% efficiency above which the time resolution is shown.}
\end{figure}

Figure~\ref{fig:results} (left) shows the efficiency as a function of the sensor bias voltage. Up to $1\times10^{15}$~\fluenceunit, the loss of gain is compensated by a moderate increase of the sensor bias voltage, and the efficiency is above 98.7\% at 180~V. At $3\times10^{15}$~\fluenceunit a bias of 400~V is needed to reach 97\%, while at \maxfluence the efficiency stays below 10\% up to 300~V, the highest sensor bias voltage reachable before the early breakdown of this ASIC.

\section{Time Resolution}
\label{sec:timing}

The time resolution is measured for the pixel recorded by the WaveMaster oscilloscope, following the method of~\cite{Zambito_2023, Paolozzi2025}. The MCP arrival time is defined as the 50\% constant-fraction crossing, and the DUT arrival time as the crossing of a fixed threshold: the integer value in mV closest to $7\,\sigma_{\mathrm{V}}$ (usually 4--6~mV). After a time-walk correction based on signal amplitude, we fit the distributions of the time differences between the three detector pairs with Gaussian functions and extract each detector's time resolution from the three standard deviations. Only operating points with an efficiency above 75\% are considered, which excludes the ASIC irradiated to \maxfluence and the one irradiated to $3\times10^{15}$~\fluenceunit below 350~V.

Figure~\ref{fig:results} (right) shows the time resolution as a function of the sensor bias voltage. Up to $1\times10^{15}$~\fluenceunit, it reaches 13--16~ps at 180~V, close to that of the unirradiated ASIC, while at lower sensor bias voltages it degrades with fluence. At $3\times10^{15}$~\fluenceunit the time resolution is 30~ps at 400~V.

\section{Signal Amplitude and Slew Rate}
\label{sec:amplitude}

To relate these results to gain loss, we measured the most probable amplitude and the slew rate, averaged over the four pixels. Only tracks within 35~$\mu$m of the pixel center are used: in this region charge sharing with the neighboring pixels is negligible, and the signal is not affected by the drop of the electric field towards the inter-pixel region. The amplitude is the waveform maximum within the signal window. No threshold is applied to the DUT signal, so the amplitude distribution is not truncated at low values; events are selected using only the MCPs and the telescope. When the signal is small, this maximum can be a noise fluctuation rather than the particle signal. The amplitude distribution is fitted with a Landau distribution convolved with a Gaussian, and only operating points where the signal is above the noise maxima in all four pixels are considered. The slew rate is the slope of the signal at the efficiency threshold of $7\,\sigma_{\mathrm{V}}$, estimated, using only signals above $8\,\sigma_{\mathrm{V}}$, as $2\,\sigma_{\mathrm{V}}/(t_{8\sigma}-t_{6\sigma})$, where $t_{N\sigma}$ is the time at which the signal crosses $N\,\sigma_{\mathrm{V}}$.

\begin{figure}[htbp]
\centering
\begin{tikzpicture}
\node[anchor=south west,inner sep=0] (img) at (0,0) {\includegraphics[width=.497\textwidth]{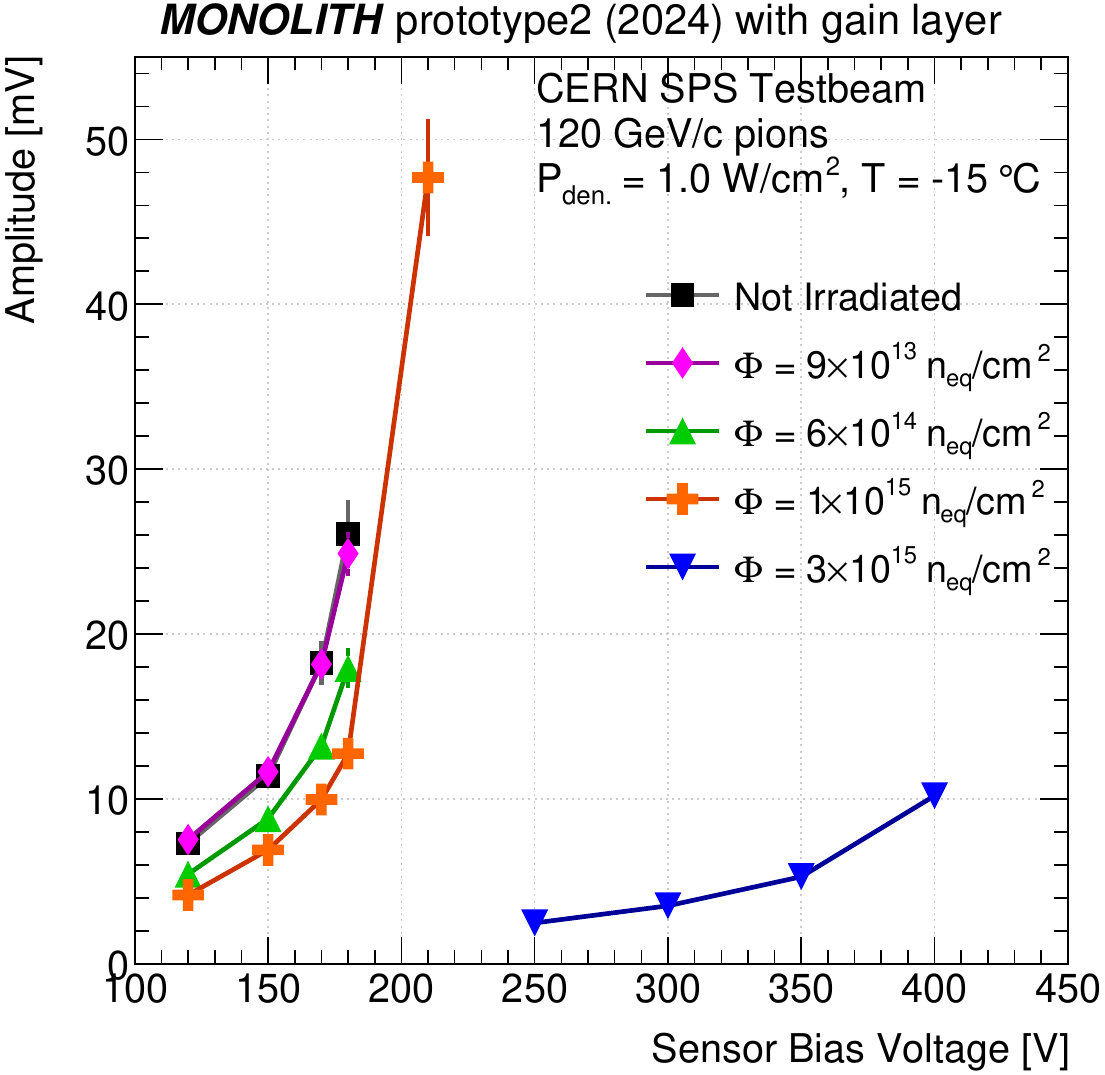}};
\begin{scope}[x={(img.south east)},y={(img.north west)}]
\node[text=red,font=\sffamily\bfseries\large] at (0.732,0.346) {Preliminary};
\end{scope}
\end{tikzpicture}
\hfill
\begin{tikzpicture}
\node[anchor=south west,inner sep=0] (img) at (0,0) {\includegraphics[width=.497\textwidth]{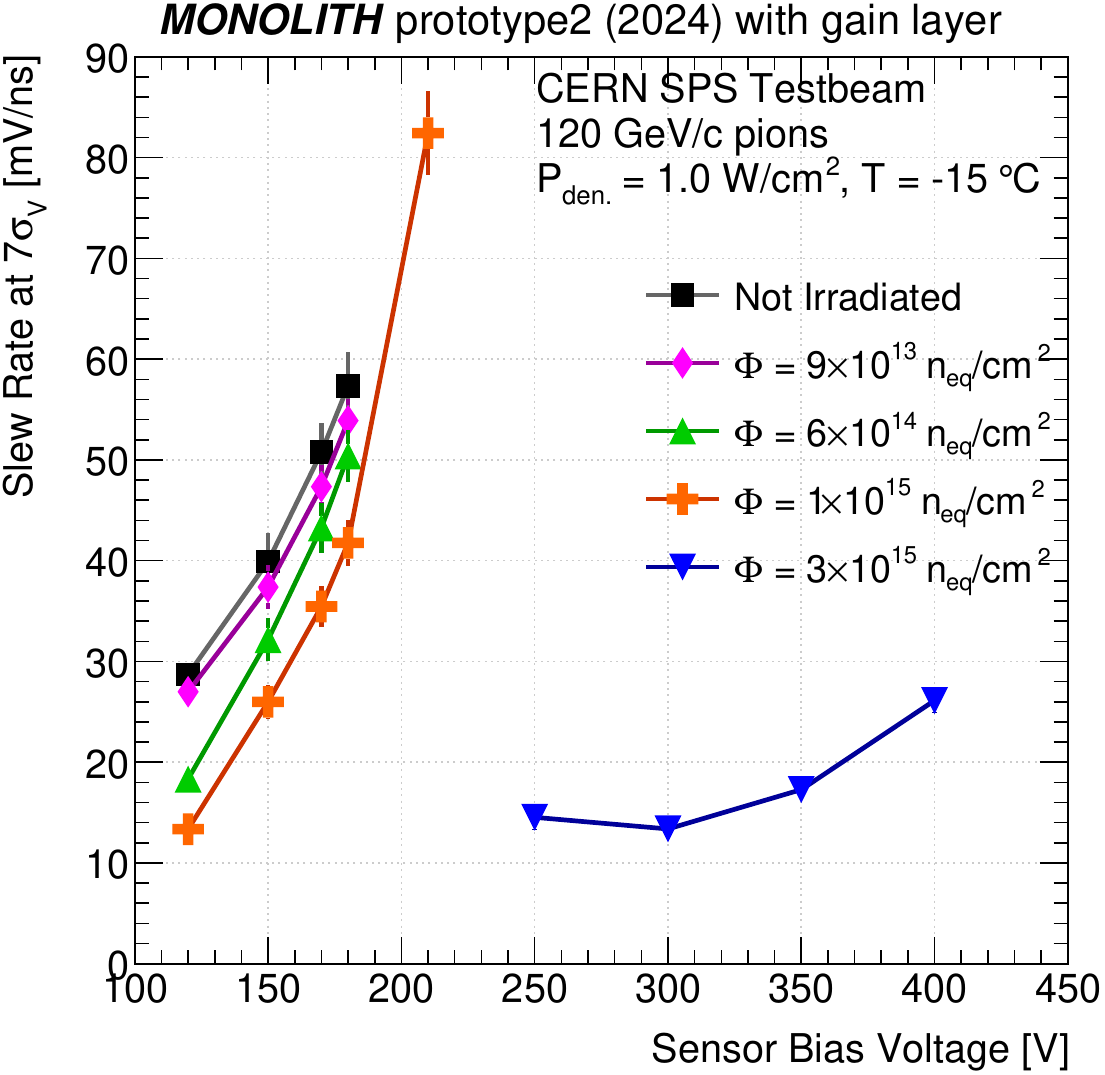}};
\begin{scope}[x={(img.south east)},y={(img.north west)}]
\node[text=red,font=\sffamily\bfseries\large] at (0.62,0.40) {Preliminary};
\end{scope}
\end{tikzpicture}
\caption{\label{fig:ampslew} Most probable amplitude (left) and slew rate at $7\,\sigma_{\mathrm{V}}$ (right), averaged over four pixels for tracks within 35~$\mu$m of the pixel center, as a function of the sensor bias voltage for each fluence, at \pdensity = 1.0~W/cm$^2$. Only operating points with the signal above the noise maxima in all four pixels are shown.}
\end{figure}

At fixed sensor bias voltage, the most probable amplitude decreases with fluence (figure~\ref{fig:ampslew}, left), by about a factor of two at 180~V from the unirradiated ASIC to $1\times10^{15}$~\fluenceunit. The sensor bias voltage needed to recover the same amplitude increases by a few tens of volts up to $1\times10^{15}$~\fluenceunit and by about 260~V at $3\times10^{15}$~\fluenceunit, while at \maxfluence the signal remains at the level of the noise up to 300~V, so these data points are excluded from the figure. The slew rate follows the same trend as the most probable amplitude (figure~\ref{fig:ampslew}, right), which explains the degraded time resolution.

\section{Conclusions}
\label{sec:conclusions}

Monolithic PicoAD prototypes produced in 130~nm SiGe BiCMOS technology were irradiated with 18~MeV protons up to \maxfluence and tested with 120~GeV/c pions. Preliminary results at a front-end electronics power density of 1.0~W/cm$^2$ show that up to $1\times10^{15}$~\fluenceunit the loss of gain can be compensated by increasing the sensor bias voltage by a few tens of volts: at 180~V the efficiency is above 98.7\% and the time resolution is 13--16~ps, close to that of the unirradiated ASIC. At $3\times10^{15}$~\fluenceunit a bias of 400~V restores an efficiency of 97\% with a time resolution of 30~ps, while at \maxfluence the efficiency stays below 10\% up to 300~V, the maximum sensor bias voltage allowed by an early breakdown; increasing the breakdown voltage would allow higher bias and is a possible improvement for future prototypes. The most probable amplitude and slew rate, which decrease with fluence at fixed bias, confirm that these trends are driven by gain loss. These results identify the gain layer's radiation tolerance as the factor limiting PicoAD operation at fluences above about $10^{15}$~\fluenceunit, and they provide input for optimizing the gain-layer design for higher fluences.

\acknowledgments
This research is supported by the Swiss National Science Foundation (SNSF) project ``A new generation of radiation-hard 4D silicon sensors for the High Luminosity LHC and future colliders'' (grant 10004615) and by the Horizon 2020 MONOLITH ERC Advanced Grant ID: 884447. The authors thank Coralie Husi, Javier Mesa, Gabriel Pelleriti, and the technical staff at the University of Geneva and IHP Microelectronics. The authors also acknowledge EUROPRACTICE for providing design tools and MPW fabrication services, and the CERN SPS team for their valuable contributions.

\bibliographystyle{JHEP}
\bibliography{biblio.bib}
\end{document}